\documentclass[aps,twocolumn,longbibliography]{revtex4-1}

\usepackage{graphicx}
\usepackage{dcolumn}
\usepackage{bm}
\usepackage{hyperref}
\usepackage{amsmath, amssymb}
\usepackage{mathtools}
\usepackage{color}
\usepackage[none]{hyphenat}

\hypersetup{pdftex,
  breaklinks=true,
  colorlinks=true,
  urlcolor=blue,
  linkcolor=blue,
  citecolor=blue,
  }

\begin{document}

\title{Ligand-Dependent Stability and ORR/OER Activity of Single-Layer \\ Metal-Organic Frameworks}   
\author{Walter Orellana}
\email{worellana@unab.cl}
\affiliation{Departamento de F\'isica y Astronom\'ia, Facultad de Ciencias Exactas, Universidad Andres Bello, 
Sazi\'e 2212, Santiago 8370136, Chile}


\begin{abstract}
Two-dimensional metal-organic frameworks (MOFs) offer a versatile platform for electrocatalysis, combining 
structural tunability with exposed metal active sites. However, the factors governing their electrochemical 
stability and catalytic performance remain poorly understood. Using first-principles calculations, we 
investigate the structural and electronic properties, electrochemical stability, and catalytic activity for oxygen reduction 
and oxygen evolution reactions (ORR/OER) of single-layer MOFs M$_3$(Ligand)$_2$, with M = Fe, Co, Ni and 
Ligand = THT (2,3,6,7,10,11-triphenylenehexathiol), HHTP (2,3,6,7,10,11-hexahydroxytriphenylene), and HITP 
(2,3,6,7,10,11-hexaiminotriphenylene). 
We show that the electronic response of the metal centers to adsorbed reaction intermediates is strongly dependent on 
the metal-ligand coordination environment. Dithiolene- and dioxolene-coordinated frameworks, M$_3$(THT)$_2$ and 
M$_3$(HHTP)$_2$, exhibit robust electrochemical stability across a wide pH range or under alkaline conditions, 
whereas diamine-coordinated M$_3$(HITP)$_2$ frameworks are intrinsically unstable and prone to degradation. Among 
the systems studied, Co$_3$(HHTP)$_2$ and Fe$_3$(THT)$_2$ display the lowest ORR and OER overpotentials, 
respectively, approaching the benchmark activities of Pt(111) and IrO$_2$(110) while maintaining robust electrochemical 
stability over a broad pH range. Overall, these results identify metal-ligand coordination as a key descriptor governing the 
stability-activity relationship in two-dimensional MOF electrocatalysts.
\end{abstract}

\maketitle

\section{Introduction}
Metal-organic frameworks (MOFs) have emerged as a compelling class of electrocatalysts for sustainable energy 
conversion and storage owing to their structural modularity and chemical tunability. Precise control over coordination 
environments, porosity, and electronic structure enables the rational design of active sites through targeted metal selection, 
positioning MOFs among the most promising precious-metal-free catalysts. Consequently, MOF-based materials have 
been explored for key electrochemical reactions, including the oxygen reduction reaction (ORR), oxygen 
evolution reaction (OER), and hydrogen evolution reaction (HER), which are central to fuel cells, metal-air batteries, and 
water electrolyzers.\cite{huanguang2017,meiqizha2021,sinjinli2026,yuanhangxu2025}

Among this structures, two-dimensional metal-organic frameworks (2D MOFs) have recently gained significant attention 
as an emerging platform for single-atom electrocatalysis.\cite{chan2025bi,cheng2022hi,li2020bi,fu2025fe,rongmeizhu2025} 
Their high chemical stability, dense population of accessible metal sites, and well-defined coordination networks facilitate the 
formation of uniformly dispersed, atomically isolated active centers with tunable electronic properties.\cite{ruofanli2024} 
Structurally, these materials predominantly feature three coordination motifs, metal-bis(dioxolane) (MO$_4$), 
metal-bis(diamine) (MN$_4$), and metal-bis(dithiolene) (MS$_4$), each imparting distinct electronic characteristics and 
catalytic behavior.

Early research efforts exploring the electrocatalytic properties of 2D MOFs include Ni$_3$(HITP)$_2$ 
(HITP = 2,3,6,7,10,11-hexaiminotriphenylene) for ORR in alkaline solutions,\cite{miner2016} Co$_3$(HHTP)$_2$ 
(HHTP = 2,3,6,7,10,11-hexahydroxytriphenylene) for OER  in alkaline solutions,\cite{mingdao2018} and Co$_3$(THT)$_2$ 
(THT = 2,3,6,7,10,11-triphenylenehexathiol) for HER in acidic solutions.\cite{clough2015,dong2015} These conductive 2D MOFs exhibit catalytic 
activities that are competitive with state-of-the-art precious metal catalysts. Subsequent studies have further developed the 
catalytic potential of 2D MOFs,\cite{feng2018,hongxing2018,jiawenli2021} demonstrating their versatility across a broad 
range of electrochemical reactions, including
ORR,\cite{park2020,qianzhao2021} 
OER,\cite{xiao2022,wang2024} 
HER,\cite{pathak2024,xing2025,chen2021cofe,chen2021co} and the electroreduction of
CO$_2$\cite{yang2022,yi2021} and 
N$_2$.\cite{cui2019,li2020} 

In parallel, theoretical studies have systematically examined the stability, electronic structure, and catalytic properties of 
2D MOFs with diverse coordination motifs, including
MS$_4$,\cite{stampfl2018,wang2022} 
MSe$_4$,\cite{xu2023two}
MN$_4$,\cite{xuejingyang2018,wang2020bi,abidin2023,das2023bi,gao2024dual,orellana2025} 
MO$_4$,\cite{mortazavi2019,gao2022be,wang2023spin,wei2024un,hoyos-sinchi2025,souza2025} 
and mixed environments.\cite{dong2017,wei2022no,rwang2022,zhou2024me,youxiwang2025} 
These studies consistently demonstrate that the metal-ligand coordination environment is a key parameter for 
tuning the electronic structure and the adsorption energetics of reaction intermediates, thereby governing catalytic 
activity. However, despite this growing body of work, the electrochemical stability and degradation of 2D MOFs 
under realistic operating conditions, an essential prerequisite for practical deployment, remain comparatively 
underexplored. In addition, the role of ligand regulation, through electronic effects, coordination chemistry, and 
functional-group modification, on both the electrochemical stability and catalytic activity of single-layer MOFs has 
not been sufficiently investigated. Addressing this gap is crucial for establishing rational design principles that 
simultaneously optimize performance and durability in MOF-based electrocatalysts.

In this work, we employ density functional theory (DFT) calculations to investigate the electronic structure, 
electrochemical stability, and ORR/OER activity of 2D MOFs M$_3$(THT)$_2$, M$_3$(HHTP)$_2$, and 
M$_3$(HITP)$_2$ (M = Fe, Co, Ni). Efficient and durable electrocatalysts for the oxygen reduction and evolution 
reactions are critical to advancing electrochemical energy-conversion technologies, particularly given the stringent 
stability requirements imposed by acidic and alkaline environments. Here, a screened hybrid functional 
with dispersion corrections, combined with implicit solvation, is used to accurately describe reaction energetics and 
metal-ligand interactions. Electrochemical stability is assessed via surface Pourbaix analysis, while catalytic activity 
is quantified in terms of thermodynamic overpotentials. Our results indicate that the metal-ligand coordination 
environment strongly influences both stability and activity, and suggest that metal-bis(dioxolene) motifs represent 
a promising design principle for achieving enhanced electrochemical stability alongside high ORR/OER performance 
in 2D MOFs.

\section{Computational details}
Spin-polarized DFT calculations were carried out using the Vienna Ab Initio Simulation Package (VASP 6.5).\cite{vasp} 
The exchange-correlation energy was treated using the screened hybrid HSE06 functional,\cite{hse03,hse06} together 
with the vdW-DF2 functional\cite{vdw-df2} to take account of dispersive van der Waals interactions.
The projector augmented wave (PAW) method was employed to describe the interaction between core and 
valence electrons.\cite{blochl1994} All simulations were performed using a plane-wave energy cutoff of 400~eV, 
with Brillouin zone sampling conducted on a $2\times2\times1$ k-point mesh. The 2D-MOF crystalline structure 
was modeled using a hexagonal unit cell with a vaccum region of 10~\AA. Full geometry optimization was carried 
out until the residual forces on all atoms were below 0.025~eV/\AA. The electronic self-consistency criterion was 
set to a convergence threshold of 10$^{-5}$~eV. Data analysis and visualization were performed using the 
VASPKIT\cite{vaspkit} and VESTA\cite{vesta} software packages, respectively.

The ORR and OER activities at a metal center of the 2D MOFs were evaluated through overpotential 
calculations based on the computational hydrogen electrode approach developed by N\o rskov et 
al.\cite{norskov2004} This method assesses the adsorption strength of reaction intermediates (OH$^*$, 
O$^*$, and OOH$^*$) at the catalyst's active site by computing the adsorption free energy, given by 
$\Delta G = \Delta E_{\rm DFT} + E_{\rm ZPE} - T\Delta S$. Here, the zero-point energy ($E_{\rm ZPE}$) 
and entropic contributions ($T\Delta S$) were obtained from the vibrational frequencies of the adsorbed 
intermediates, keeping the catalyst surface fixed. Entropy and vibrational data for gas-phase molecules 
were taken from the NIST database.

Solvent effects on adsorbate binding energies were corrected to account for hydrogen-bonding interactions 
involving OH$^*$ and OOH$^*$, which slightly modify the adsorption strength by stabilizing these intermediates 
through solvation. These corrections were evaluated for each MOF using the continuum dielectric model implemented 
in VASPsol.\cite{mathew2014} Numerical results are provided in Table~S1.

Electrochemical stability under acidic and alkaline conditions was assessed via surface Pourbaix analysis. 
The surface work function, representing the energy required to remove an electron from the surface (typically 
from the metal center), was used as an estimate of the standard oxidation potential of the  2D-MOF surface, 
providing a robust descriptor of stability across varying pH conditions.

\section{Results and Discussion}
\subsection{Structural and electronic properties}
\begin{figure}[t]
\centering
\includegraphics[width=8.5cm]{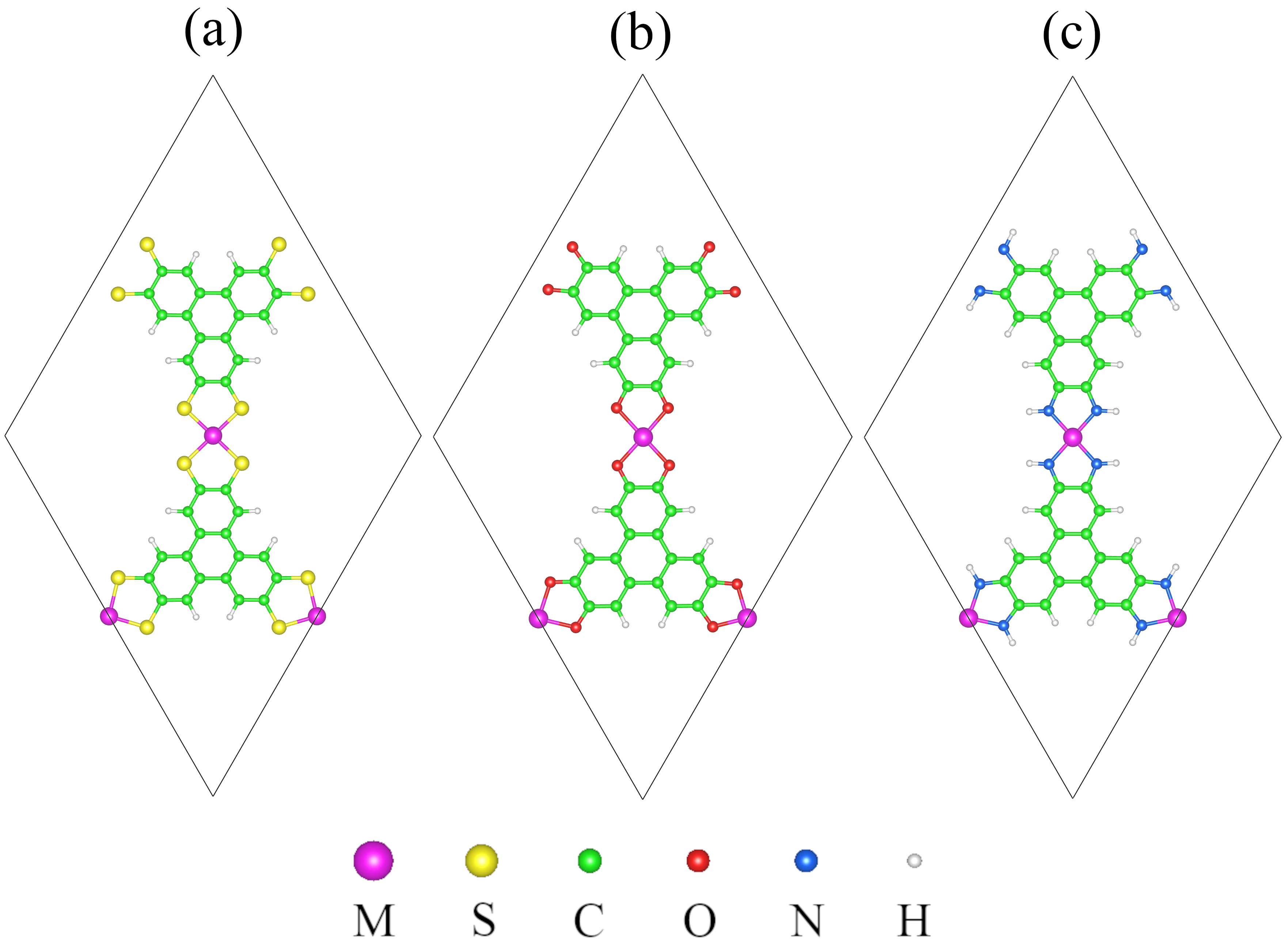}
\caption{Atomic geometry of single-layer MOFs in the hexagonal unit-cell representation: 
(a) M$_3$(THT)$_2$, (b) M$_3$(HHTP)$_2$, and (c) M$_3$(HITP)$_2$, where M is the metal center.}
\label{f1}
\end{figure}

Figure~\ref{f1} presents the equilibrium geometry of M$_3$(THT)$_2$, M$_3$(HHTP)$_2$, and M$_3$(HITP)$_2$
in the hexagonal unit-cell representation. Theses frameworks are formed by the a metal center coordinated with dithiolene 
(MS$_4$), dioxolane (MO$_4$), and diamine (MN$_4$) ligands, respectively. The stability of the single-layer structures 
was evaluated by calculating the metal binding energy ($E_b$), using the equation:
\begin{equation}
E_b = E_t[{\rm M_{3}(Ligand)_{2}}] - E_t[{\rm M_{2}(Ligand)_{2}}] - E_t[{\rm M}],
\end{equation}
where $E_t[{\rm M_{2}(Ligand)_{2}}]$ is the energy of the single-layer MOF with a metal vacancy and $E_t[{\rm M}]$ 
is the energy of the isolated metal atom. 
Our results indicate strong metal-ligand interactions in the M$_3$(THT)$_2$ and M$_3$(HHTP)$_2$ frameworks, with 
metal binding energies ranging from -6.5 to -7.9~eV. In contrast, the metal binding energies in M$_3$(HITP)$_2$ are 
approximately half as large in magnitud, indicating substantially weaker metal-ligand coordination as compared with 
M$_3$(THT)$_2$ and M$_3$(HHTP)$_2$. The predicted high structural stability of the M$_3$(Ligand)$_2$ frameworks 
is consistent with experimental reports, particularly for Co$_3$(HHTP)$_2$,\cite{mingdao2018} Ni$_3$(HITP)$_2$,\cite{miner2016} 
Co$_3$(THT)$_2$,\cite{clough2015} and  Cu$_3$(HHTP)$_2$,\cite{snook2022}
Additionally, we evaluate the stability of the frameworks containing a metal vacancy, using an expression analogous to 
Eq. (1), but replacing  $E_t[{\rm M}]$ with $\mu_{\rm M}$, were $\mu_{\rm M}$ denotes the chemical potential of the metal, 
taken as the total energy per atom in the bulk metal phase. The calculated vacancy formation energies range from -3.4 
to -4.8 eV, indicating that metal vacancies are thermodynamically stable in all considered frameworks. 
Furthermore, work-function calculations reveal that frameworks incorporating diamine (MN$_4$) ligands exhibit lower work-function 
values, indicating a greater tendency for electron withdrawing compared with frameworks containing other ligand types. 
Table~\ref{t1} summarizes the structural and electronic properties of the single-layer MOFs.
\begin{table*}[t]
\centering
\caption{Structural and electronic properties of single-layer M$_3$(THT)$_2$, M$_3$(HHTP)$_2$,  M$_3$(HITP)$_2$ 
for M = Fe, Co, and Ni. Calculated values include the lattice constant of the hexagonal unit cell ($a$), work function ($\Phi$), 
band gap energy ($E_{g}$), total magnetic moment per unit cell ($m$), metal binding energy ($E_b$), and formation energy of 
the metal vacancy ($E_{f}$).}
\label{t1}
\begin{ruledtabular}
\begin{tabular}{lcccccc}
2D MOF  & $a$~(\AA) & $\Phi$~(eV)   & $E_{g}$~(eV) & $m$~($\mu_{\rm B}$) & $E_b$~(eV) & $E_f$~(eV)  \\
\hline
 Fe$_3$(THT)$_2$     & 23.06 & 5.74  & 0.15 & 6 & -7.43  & -4.57  \\
 Fe$_3$(HHTP)$_2$   & 21.58 &  5.40 & 0.22 &12& -6.62  & -3.76 \\
 Fe$_3$(HITP)$_2$    & 21.82 &  4.22 & 0.39 &10 & -7.60   & -4.73  \\
 Co$_3$(THT)$_2$     & 23.13 &  5.80 & 0.16 & 3 &  -7.70  &  -4.65 \\
 Co$_3$(HHTP)$_2$  & 21.47 & 5.44  & 0.53 & 5 & -6.51   & -3.46  \\
 Co$_3$(HITP)$_2$    & 21.73  & 4.31 &  0.0  & 3 & -7.86   & -4.81  \\
 Ni$_3$(THT)$_2$      & 23.01  & 5.77  & 0.55 & 0 &  -3.68  & -4.47 \\
 Ni$_3$(HHTP)$_2$   & 21.37 & 5.52  & 0.56 & 2 &  -2.58  & -3.37  \\
 Ni$_3$(HITP)$_2$     & 21.72 &  4.11  &  0.0  & 0 &  -3.68  & -4.47  \\
\end{tabular}
\end{ruledtabular}
\end{table*}

The interaction between metal centers and ligands in M$_3$(Ligand)$_2$ frameworks combines substantial ionic character 
with covalent orbital overlap, yielding electronic band structures governed by the metal magnetic moment, magnetic coupling, 
and the local electronic environment. In terms of electronic properties, most M$_3$(Ligand)$_2$ frameworks exhibit small 
band gaps in the range of approximately 0.2--0.6 eV, as shown in Figure~S1. Notable exceptions are Co$_3$(HITP)$_2$  
and Ni$_3$(HITP)$_2$, which display metallic behavior, in contrast to Fe$_3$(HITP)$_2$. 

Within this context, the semiconducting behavior of Fe-HITP originates from strong exchange 
splitting associated with its large magnetic moment, which separates the spin-resolved bands. In contrast, the metallic character 
of Co-HITP and Ni-HITP reflects their moderate and vanishing magnetic moments, respectively. A clear correlation therefore 
emerges between magnetic moment and charge-transport behavior across the series. Fe-HITP exhibits a large magnetic 
moment (10~$\mu_{\rm B}$), stabilizing a high-spin configuration and opening a band gap. Co-HITP remains metallic despite 
moderate spin polarization (3~$\mu_{\rm B}$), whereas Ni-HITP is nonmagnetic, consistent with delocalized $d$ states and 
metallic electronic structure. These trends highlight the competition between exchange interactions and metal-ligand hybridization 
in governing electronic transport.

To further elucidate the role of the metal center, we evaluated the $d$-band center ($\varepsilon_d$), defined as the average 
energy of the metal $d$ states relative to the Fermi level.\cite{hammer1995} The calculated values (Table~\ref{t2}) reveal that 
HITP-based MOFs exhibit a systematic downward shift of $\varepsilon_d$ relative to the Fermi level compared with frameworks 
containing other ligands, independent of the metal species. Figure~S2 shows the total density of states (DOS) for 
Fe$_3$(HITP)$_2$, Co$_3$(HITP)$_2$, and Ni$_3$(HITP)$_2$, together with the corresponding $d$-electron partial density 
of states (PDOS), with $\varepsilon_d$ explicitly indicated. Fe-HITP, with $\varepsilon_d$ closest to the Fermi level, displays 
strong spin polarization and pronounced exchange splitting. As $\varepsilon_d$ shifts downward from Fe to Co to Ni, the density 
of $d$ states near the Fermi level decreases, suppressing spin polarization and favoring itinerant charge transport. Consequently, 
Co-HITP remains conductive with moderate magnetization, while Ni-HITP is nonmagnetic and metallic.

\subsection{Electrochemical stability}

The electrochemical stability of the single-layer M$_3$(Ligand)$_2$ frameworks across the pH range was 
evaluated by surface Pourbaix diagrams, showing the electrode potential as a function of pH.\cite{jerkiewicz2020} 
This analysis accounts for the redox reactions:

\begin{equation}
(\text{M}^{z+})_{3}\text{(Ligand)}_{2}+ze^{-}  \leftrightharpoons \text{M}_{3}\text{(Ligand)}_{2},
\label{reaction1}
\end{equation}
\begin{equation}
\text{M}_{3}\text{(Ligand)}_{2}+\text{H}^{+}+e^{-} \leftrightharpoons \text{H}^{*},
\label{reaction2}
\end{equation}
\begin{equation}
\text{OH}^{*}+\text{H}^{+}+e^{-} \leftrightharpoons \text{M}_{3}\text{(Ligand)}_{2} +\text{H}_{2}\text{O},
\label{reaction3} 
\end{equation}
\begin{equation}
\text{O}^{*}+2\text{H}^{+}+2e^{-} \leftrightharpoons \text{M}_{3}\text{(Ligand)}_{2} +\text{H}_{2}\text{O},
\label{reaction4} 
\end{equation}
where, $z$ is the number of electrons transferred. Reaction (2) describes the oxidation of the 
coordinated metal in pristine M$_3$(Ligand)$_2$ structures, while reactions (3)--(5) describe the proton-electron 
transfer processes involved in H, O, and OH adsorption on the metal, respectively. Standard electrode 
potentials relative to the standard hydrogen electrode (SHE) were determined using the computational 
hydrogen electrode model,\cite{norskov2004} which describes the electrochemical potential of the 
2H$^+$ + 2$e^-$ $\leftrightharpoons$ H$_2$ half-cell reaction with that of molecular hydrogen at pH = 0.

The surface Pourbaix plots were constructed under standard conditions at 298~K using the Nernst 
equation, following the methodology described previously:\cite{dobrota2022}

\begin{itemize}
\item[(i)] Oxidation of the coordinated metal (reaction \ref{reaction1}):\\
\begin{equation}
E(\text{M}^{z+})=E^{\circ}(\text{M}^{z+}) - \frac{0.059}{z}\times \text{log}\,a(\text{M}^{z+}),
\end{equation}
\item[(ii)] Reduction via H adsorption (reaction \ref{reaction2}):\\
\begin{equation}
E(\text{H}^{*})=E^{\circ}(\text{H}^{*}) - 0.059 \times \text{pH},
\end{equation}
\item[(iii)] Oxidation via OH adsorption (reaction \ref{reaction3}):\\
\begin{equation}
E(\text{OH}^{*})=E^{\circ}(\text{OH}^{*}) - 0.059 \times \text{pH},
\end{equation}
\item[(iv)] Oxidation via O adsorption (reaction \ref{reaction4}):\\
\begin{equation}
E(\text{O}^{*})=E^{\circ}(\text{O}^{*}) - 0.059 \times \text{pH}, 
\end{equation}
\end{itemize}
where $E$ is the electrode potential of the galvanic cell, $E^{\circ}$ the standard electrode potential,
and  $a(\rm{M}^{z+}$) the ionic activity. $E^{\circ}$ is calculated as
\begin{equation}
E^{\circ}(X^*)=\Delta G_{X^*}/{eF}, 
\end{equation}
where $\Delta G_{X^*}$ is the adsorption free energy of the $X$ adsorbates on the metal center ($X$= H, OH, and O) 
and $F$ is the Faraday constant. We consider $a(\mathrm{M}^{z+})$ = $1\times 10^{-8}$ and $z=1$.

The standard oxidation potential of the coordinated metal, $E^{\circ}(\text{M}^{1+})$, was estimated based 
on the electronic work function ($\Phi$) of the pristine M$_3$(Ligand)$_2$ surfaces, under the assumption 
that electron removal occurs primarily from the metal centers. This assumption is supported by spin density 
plots [see Figure~S3(f)], which show that unpaired electrons are localized at the metal sites, suggesting that these 
sites are the most likely electron sources of oxidation. Accordingly, the estimation of $E^{\circ}(\text{M}^{1+})$ 
follows the established linear correlation between the work function and the standard potentials of various metals, 
as recently reported by Li et al.\cite{li2022theoretical} Numerical values for the standard oxidation potentials for the 
coordinated metal and after the adsorption of O, OH, and H species are provided in Table~S3.
\begin{figure*}[t]
\centering
\includegraphics[width=17cm]{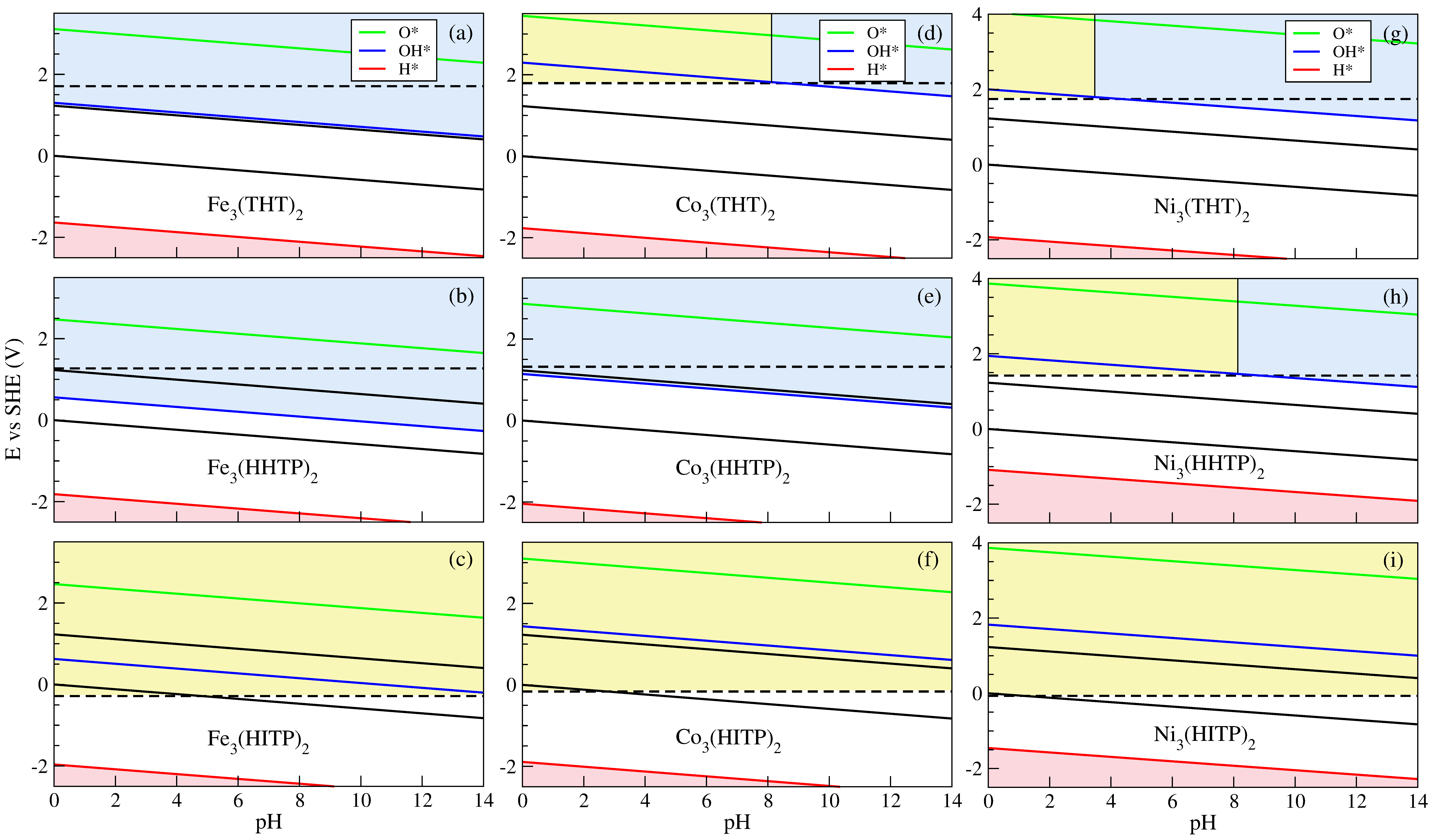}
\caption{Surface Pourbaix diagrams showing the electrode potential (E vs SHE) as a function of pH for 
Fe$_3$(Ligand)$_2$, Co$_3$(Ligand)$_2$, and Ni$_3$(Ligand)$_2$ (Ligand = THT, HHTP, HITP). The 
dashed line denotes the oxidation potential of the coordinated metal on the pristine surface, while the colored 
lines represent the oxidation potentials after adsorption of O, H, and OH species. The yellow region highlights 
the pH-potential domain where metal dissolution is expected.}
\label{f2}
\end{figure*}

Figure~\ref{f2} presents the surface Pourbaix diagrams for the frameworks investigated. The dashed line represents 
the metal oxidation potential of the pristine (adsorbate-free) surface. Instability in Pourbaix plots is evaluated 
by comparing the oxidation potential of the pristine surface with that obtained after OH adsorption. If the latter is 
energetically more favorable, this indicates that OH$^*$ can withdraw an electron from the metal center, potentially 
destabilizing it and ultimately promoting metal dissolution. Conversely, if the oxidation potential of the metal remains 
higher, electron withdrawal upon OH adsorption is energetically unfavorable. The yellow region in Fig.~\ref{f2} 
highlights the pH range in which the metal becomes unstable upon OH adsorption. We find that MOFs containing 
the HITP ligand are unstable across the entire pH range, irrespective of the metal center. This behavior correlates 
well with their work functions and metal binding energies, which are the lowest among the MOFs considered 
(Table~\ref{t1}). These results suggest that the electrochemical stability of single-layer MOFs is strongly linked to 
the metal-ligand coordination strength and the associated work function. The most electrochemically stable MOFs are 
Fe$_3$(THT)$_2$, Fe$_3$(HHTP)$_2$, and Co$_3$(HHTP)$_2$, which remain stable across the full pH range. 
Co$_3$(THT)$_2$, Ni$_3$(THT)$_2$, and Ni$_3$(HHTP)$_2$ are predicted to be unstable under acidic conditions. 

\subsection{ORR and OER catalytic activity}

The four-electron ORR and OER activities of single-layer M$_3$(Ligand)$_2$ MOFs following O$_2$ adsorption at 
the metal center are analyzed using the computational hydrogen electrode model.\cite{norskov2004} In alkaline media, 
water acts as the proton donor, and the reaction produces hydroxide ions as the final product according to the overall 
reaction ${\rm O}_{2} + 2\,{\rm H_{2}O} + 4 e^{-}  \longrightarrow 4\,{\rm OH}^{-}$.\cite{shilongli2024} Consequently, 
the ORR proceeds via four elementary steps involving the sequential formation of OH$^-$ species.
\begin{equation}
{\rm O}_{2} + {\rm H_{2}O}(l) + e^{-}  \leftrightharpoons {\rm OOH}^{*} + {\rm OH}^{-},
\end{equation}
\begin{equation}
{\rm OOH}^{*} + e^{-}  \leftrightharpoons {\rm O}^{*} + {\rm OH}^{-},
\end{equation}
\begin{equation}
{\rm O}^{*} + {\rm H_{2}O}(l) + e^{-} \leftrightharpoons {\rm OH}^{*} +  {\rm OH}^{-},
\end{equation}
\begin{equation}
{\rm OH}^{*} + e^{-}  \leftrightharpoons * + {\rm OH}^{-}.
\end{equation}
For the OER, these reactions proceed in reverse. 

As an illustrative example, the equilibrium geometries, total charge densities, and spin densities of the O$_2^{*}$, 
OOH$^{*}$, O$^{*}$, and OH$^{*}$ adsorbates on the metal center of the Co$_3$(HHTP)$_2$ structure are shown 
in Figure~S3. The ORR process begins with O$_2$ adsorption on the Co center, with a binding energy of approximately 
-0.2~eV, adopting an end-on configuration. As shown by the charge density plot in Figure~S3(b), the interaction is 
predominantly dispersive, with a Co-O$_2$ bond distance of 2.26~\AA. The magnetic moment of the adsorbed complex 
is $3~\mu_{\rm B}$, consistent with a high-spin configuration. Within the computational hydrogen electrode approach, 
the first proton-electron transfer step occurs via water dissociation, forming the OOH$^{*}$ intermediate and releasing an 
hydroxide anion OH$^{-}$. The proton adsorption is accompanied by significant structural distortion  as shown Figure~S3(c). 
The subsequent O-O bond cleavage produces the O$^{*}$ adsorbate and the release of a second OH$^{-}$ [Figure~S3(d)]. 
Protonation of O$^{*}$ then yields the OH$^{*}$ intermediate, generating a third OH$^{-}$ [Figure~S3(e)], which finally 
desorbs to form the fourth OH$^{-}$ and regenerate the clean metal center. Among all intermediates, OOH$^{*}$ binds 
most strongly to the active site and is therefore  identified as the rate-limiting step in ORR/OER catalysis follow by OH$^{*}$. 
The corresponding charge density plots in Figures~S3(c) and S3(e) reveals a more covalent interaction of OOH$^{*}$  and 
OH$^{*}$ compared to that of O$_2^{*}$. Similar adsorption characteristics are observed for the other frameworks.

Table~S2 summarizes the equilibrium geometries, binding energies, and magnetic moments of O$_2$ 
adsorbed on the metal centers of the M$_3$(Ligand)$_2$ frameworks, corresponding to the first step of the ORR. The 
O$_2^{*}$ binding strength shows a pronounced dependence on the metal center, spanning a wide range from 
approximately -0.1 to -1.0~eV, with the strongest adsorption observed for Fe-based frameworks. Additionally, these 
frameworks exhibit larger magnetic moments, which can be associated with the FeO$_4$ coordination environment.
\begin{table*}[t]
\centering
\caption{Catalytic activity descriptors for single-layer MOFs, including the $d$-band center ($\varepsilon_d$) relative 
to the Fermi energy, onset potential ($U_{\rm{onset}}$), and overpotential ($\eta$). Available theoretical results for ORR 
on Pt(111)\cite{kulkarni2018} and OER on IrO$_2$(110)\cite{xu2024} are included as benchmark references 
for comparison.}
\label{t2}
\begin{ruledtabular}
\begin{tabular}{lccccc}
2D MOF&$\varepsilon_d$ (eV)
&\multicolumn{2}{c}{ORR}  
&\multicolumn{2}{c}{OER} \\
  \cline{3-4} \cline{5-6} 
 & &$U_{\rm onset}$ (V) & $\eta$ (V) & $U_{\rm onset}$ (V) & $\eta$ (V)\\
\hline
Fe$_3$(THT)$_2$         & -1.80 &  0.33 &  0.90  & 1.81 & 0.58  \\
Fe$_3$(HHTP)$_2$      & -1.62 & 0.56 &  0.67  & 2.20 & 0.97  \\
Fe$_3$(HITP)$_2$        & -1.90 & 0.63 &  0.60  & 2.31 &1.08  \\
Co$_3$(THT)$_2$        & -2.62 & -0.22&  1.45  & 1.70 & 0.47  \\
Co$_3$(HHTP)$_2$      & -1.72 &  0.70 & 0.53  & 1.93 & 0.70  \\
Co$_3$(HITP)$_2$       & -2.71 &  0.26 & 0.97  & 1.66 & 0.43  \\
Ni$_3$(THT)$_2$         & -2.53 & -0.29 & 1.52  & 2.05 & 0.82  \\
Ni$_3$(HHTP)$_2$       & -2.74 & 0.06 & 1.17  & 1.95 & 0.72   \\
Ni$_3$(HITP)$_2$        & -2.99 & -0.17 & 1.40  & 2.04 & 0.81  \\
Pt(111)                          & - & 0.80  & 0.43  &  -      & -        \\
IrO$_2$(110)                & - &  -       &   -      & 1.88 & 0.65 \\
\end{tabular}
\end{ruledtabular}
\end{table*}

To assess the energetics of the ORR/OER reactions, we plotted adsorption free energy profiles for the reaction 
intermediates OOH$^{*}$, O$^{*}$, and OH$^{*}$, each bound to the metal cation of M$_3$(Ligand)$_2$. 
The reaction steps proceed spontaneously at zero applied potential with respect to the reversible hydrogen 
electrode (RHE) ($U = 0~{\rm V}$). At the standard thermodynamic equilibrium potential ($U = 1.23~{\rm V}$), the 
free energy is lowered proportionally to the number of electrons transferred in each step. The applied potential at 
which all steps become thermodynamically favorable is known as the onset potential ($U_{\rm onset}$). The 
theoretical overpotential ($\eta$), an indicator of ORR/OER electrocatalytic efficiency, is calculated as the difference 
between the equilibrium potential and the onset potential: $\eta_{\rm ORR} = 1.23~{\rm V} - U_{\rm onset}$ and 
$\eta_{\rm OER} = U_{\rm onset} - 1.23~{\rm V}$. 

Details of the methodology used to compute adsorption free energies, as well as ORR/OER onset potentials and 
overpotentials, are provided in the Supplementary Materials. Figures S4-S6 show the free-energy diagrams for 
the elementary ORR and OER steps on Fe$_3$(Ligand)$_2$, Co$_3$(Ligand)$_2$, and Ni$_3$(Ligand)$_2$, 
respectively, while the corresponding onset potentials, overpotentials, and $d$-band centers are summarized in 
Table~\ref{t2}. Theoretical results for Pt(111) and IrO$_2$(110) are included as benchmark surfaces for ORR and 
OER. Pt(111) is widely used as the ORR reference due to its near-optimal binding of oxygenated intermediates 
and low overpotential,\cite{kulkarni2018} whereas IrO$_2$(110) represents the state-of-the-art OER catalyst in 
acidic media, combining high activity and stability.

The analysis of the M$_3$(Ligand)$_2$ frameworks reveals no universal or systematic dependence of catalytic 
performance on either the metal center or ligand identity across the full dataset, highlighting the complexity of 
structure-activity relationships in these systems. Within subsets sharing the same ligand, ORR overpotentials 
follow the trend Fe $<$ Co $<$ Ni. This behavior can be rationalized using the $d$-band center as an activity 
descriptor and is consistent with a progressive upward shift of $\varepsilon_d$ toward the Fermi level. A 
$\varepsilon_d$ closer to the Fermi level generally leads to stronger adsorption of reaction intermediates, 
whereas a deeper $\varepsilon_d$ results in weaker adsorption, thereby modulating ORR activity.\cite{hammer1995}
In contrast, OER performance does not exhibit a monotonic dependence on metal identity. Likewise, when 
varying the ligand at a fixed metal center, no clear trends in either ORR or OER overpotentials are observed, 
indicating that ligand substitution exerts a subtler, site- and intermediate-specific electronic influence than metal 
substitution. Bader charge analysis (Table~S1) further shows that Ni$_3$(Ligand)$_2$ frameworks display 
greater charge transfer from Ni to the OH* and OOH* intermediates than their Fe and Co counterparts, independent 
of ligand identity. This enhanced charge donation increases metal-adsorbate covalency, leading to stronger 
intermediate adsorption and, consequently, higher overpotentials. Overall, these results underscore the intricate 
interplay between metal electronic structure, metal-ligand covalency, and adsorbate binding energetics.

Among the systems studied, Co$_3$(HHTP)$_2$ exhibits the highest ORR activity, with an overpotential comparable 
to that of Pt(111) (0.43 V), in agreement with experimental observations.\cite{mingdao2018} For the OER, 
Fe$_3$(THT)$_2$, Co$_3$(THT)$_2$, and Co$_3$(HITP)$_2$ outperform the IrO$_2$(110) benchmark (0.65 V), 
whereas the remaining frameworks display larger overpotentials and are therefore less competitive. Ligand substitution 
alters the ligand field and metal-ligand covalency, inducing shifts in the $d$-band center $\varepsilon_d$ and thereby 
tuning catalytic behavior. Optimal activity is achieved when M($d$)-adsorbate hybridization leads to intermediate 
adsorption strengths, such that antibonding states are neither overly depleted nor excessively populated. Consistent 
with this picture, lower overpotentials in the present systems correlate with $\varepsilon_d$ values closer to the Fermi 
level.

Finally, catalytic activity must be considered together with electrochemical stability. Combining Pourbaix stability 
analysis with the calculated overpotentials identifies Fe- and Co-based frameworks with THT and HHTP ligands 
as the most promising candidates, as they exhibit both favorable ORR/OER activity and robust stability under 
the modeled electrolyte conditions, making them viable alternatives to precious-metal catalysts. In contrast, HITP-based 
frameworks generally show lower activity and reduced stability, largely independent of the metal center.

\section{Summary and Conclusions}
In summary, spin-polarized hybrid DFT calculations were employed to investigate the electronic structure, electrochemical 
stability, and ORR/OER catalytic activity of two-dimensional M$_3$(Ligand)$_2$ MOFs (M = Fe, Co, Ni; Ligand = THT, HHTP, 
and HITP), with particular emphasis on the role of metal coordination with dithiolene (MS$_4$), dioxolane (MO$_4$), and 
diamine (MN$_4$) ligands. We find that the metal-ligand coordination environment critically governs both structural 
integrity and electrochemical stability across the pH range. Frameworks based on dithiolene and dioxolane ligands exhibit 
electrochemical stability, whereas diamine-ligand MOFs are intrinsically unstable, irrespective of the metal center. 
This behavior correlates with metal-ligand binding energies and work functions, underscoring their central role in determining 
the electrochemical stability of two-dimensional MOFs.

Among the systems studied, Co$_3$(HHTP)$_2$ and Fe$_3$(THT)$_2$ display the lowest ORR and OER overpotentials, 
respectively, approaching the benchmark activities of Pt(111) and IrO$_2$(110) while retaining robust electrochemical stability 
over a broad pH range. Overall, our results suggest that both catalytic activity and degradation behavior are closely 
related to the metal-ligand coordination environment, and identify both metal-bis(dioxolane) and metal-bis(dithiolene) coordination 
motifs as an effective design principle for simultaneously mitigating degradation and achieving high ORR/OER performance in 
two-dimensional MOFs. Taken together, these findings suggest that rationally designed two-dimensional MOFs may represent 
promising, precious-metal-free candidates for future ORR/OER electrocatalysts.

\section{Acknowledgments}
We acknowledge support from the National Agency for Research and Development of Chile (ANID) through 
project FONDECYT 1230138. Computational resources were provided by Fenix HPC (UNAB) and the 
supercomputing infrastructure of the NLHPC (CCSS210001).

\bibliography{mybib}
\end{document}